\documentclass[aip,pof,preprint,floatfix,amsmath,amssymb,nofootinbib]{revtex4-2}

\usepackage{graphicx}
\usepackage{float}  
\usepackage{bm}
\usepackage{xcolor}
\usepackage[colorlinks=true,linkcolor=blue,citecolor=blue,urlcolor=blue]{hyperref}

\newcommand{\bk}{\mathbf{k}}

\begin{document}

\preprint{Submitted to Physics of Fluids}

\title{Statistical priors and dynamical constraints in the backward reconstruction of decaying turbulence}

\author{Yexiao He}
\affiliation{Department of Electrical and Computer Engineering, University of Maryland, College Park, Maryland 20742, USA}
\author{Hongyi Ke}
\affiliation{Department of Aerospace Engineering, San Diego State University, San Diego, California 92182, USA}
\author{Junhao Zhao}
\author{Bowei Tian}
\author{Ang Li}
\affiliation{Department of Electrical and Computer Engineering, University of Maryland, College Park, Maryland 20742, USA}
\author{Qi Wang}
\email{qwang4@sdsu.edu}
\affiliation{Department of Aerospace Engineering, San Diego State University, San Diego, California 92182, USA}

\date{1 December 2026}

\begin{abstract}
Reconstructing an earlier state of a turbulent flow from a later observation is ill-posed: viscosity erases the small scales of the past, and the nonlinear dynamics amplify errors at the energetic scales.
We examine two sources of the missing information in twin experiments of freely decaying two-dimensional turbulence, in which the truth is known: a statistical prior learned by a neural network, and the Navier--Stokes equations, enforced by adjoint-variational data assimilation (4DVar).
Used alone, each source trades recovering the past against reproducing the observation.
The network recovers the energetic scales of the past but, advanced in time, misses the observation at long horizons.
4DVar without a prior reproduces the observation, but the singular values of the tangent map show that the observation is insensitive to most small-scale directions of the initial state, which the optimization fills with spurious structures.
Starting 4DVar from the network and preconditioning its corrections with the mean enstrophy spectrum of the training data lowers the initial-state error several-fold relative to the network and by an order of magnitude relative to 4DVar alone, while reproducing the observation more closely than either beyond the shortest horizon.
For initial states outside the training distribution, the combination no longer improves on the network at long horizons, but such cases end with a residual above the in-distribution range and can thus be recognized without the truth.
The prior thus determines which past is typical, the equations which past is consistent with the observation, and the residual when the two disagree.
\end{abstract}

\maketitle

\section{Introduction}
\label{sec:intro}

Many questions about turbulent flows are retrospective~\cite{Zaki2025annrev,WangQZaki2025dod,WangFoster2026salto}.
When an extreme event, an intense coherent structure, or a poorly measured transient is observed, the earlier flow state that produced it explains its cause, reveals its precursors, and is the starting point for forecasting its recurrence.
In the present work, we are concerned with the simplest form of this question: given the full vorticity field of a decaying turbulent flow at time \(T\), what can be recovered of the field at an earlier time, and which source of information is responsible for the recovery?

Backward reconstruction is ill-conditioned for two reasons~\cite{zaki2021prfaps,Zaki2025annrev}.
Viscosity damps small-scale structures as the flow evolves, so a later observation carries little information about the small scales of the earlier state~\cite{wang_hasegawa_zaki_2019,wang2022observable,Ke2026}.
At the same time, the nonlinear dynamics amplify perturbations of the energetic scales over finite time~\cite{eyink2004ruelle,wang2022observable}.
As a result, many initial states satisfy the Navier--Stokes equations and match the observation to within practical tolerance~\cite{WangZaki2021,zaki2021prfaps}, and a reconstruction method must select one of them.
The selection is made by information that the observation does not contain.
This information can be explicit, as in a background term that penalizes departures from a reference state or a prior distribution from which candidate states are sampled.
It can also be implicit, as in the first guess and the metric of an iterative optimization, the iteration at which the optimization is stopped, or the training data and architecture of a neural network.
Existing approaches differ mainly in where this information comes from.

Data-driven methods draw it from data.
Neural networks trained on pairs of observations and flow fields infer the unobserved content from learned correlations.
Shallow decoders reconstruct flow fields from a few point sensors~\cite{Erichson2020}, building on data-driven sensor placement~\cite{Manohar2018}; convolutional networks recover fine-scale turbulence from coarse-grained fields~\cite{Fukami2019}; and convolutional and generative adversarial networks estimate the velocity field above a wall from measurements of wall shear stress and pressure~\cite{Guastoni2021,Guemes2021}.
These estimators are trained on instantaneous pairs, so the dynamics enter only through the data.
\citet{page2025super} showed that including the time evolution in the training loss of a super-resolution network allows it to recover scales below the resolution of the observations, and \citet{Weyrauch2025} trained a super-resolution network for isotropic turbulence with an algorithm based on variational data assimilation.
Generative models, in particular diffusion models, learn the distribution of flow states and produce samples consistent with the data, either by conditioning the generation on the observation~\cite{Shu2023,oommen2026learning} or by guiding an unconditional model with the likelihood of the observation~\cite{Chung2023DPS,Rozet2023}.

Physics-based methods draw the missing information from the governing equations.
Variational data assimilation seeks the initial or boundary conditions whose evolution under the equations best fits the observations, with the gradient of the misfit computed from the adjoint equations.
It has been used to reconstruct mean flows governed by the Reynolds-averaged equations~\cite{Foures2014}, the small scales of three-dimensional Kolmogorov flow~\cite{Li2020SmallScale}, and the state of turbulent channel flow from interior or wall observations~\cite{WangZaki2021,wang2022observable,WangZaki2025}, and other unsteady and turbulent flows~\cite{mons2016reconstruction,chandramouli20204d}.
The same adjoint fields define the domain of dependence of a measurement, that is, the earlier flow perturbations to which it is sensitive~\cite{WangQZaki2025dod}.
In these methods the prior is weak or absent, and the outcome depends on the first guess and on the metric in which the optimization is performed~\cite{zaki2021prfaps,Ke2026}.

Between these limits lie methods that combine the two sources.
Physics-informed and differentiable-solver training add the residual of the equations, or the output of a solver, to the training loss of a network~\cite{SunWang2020,Um2020,List2022,MoMagri2025,Patel2024}.
When a physics-informed network and 4DVar estimate the same minimal turbulent channel flow from sparse observations, both satisfy the equations and the data, but the accuracy of the network depends on its architecture in a way that is not known a priori~\cite{Du2023pinn4dvar}.
Score-based methods combine a learned prior with a differentiable simulator to solve inverse problems~\cite{holzschuh2023solving}.
Learned variational assimilation trains the cost function and the solver of 4DVar from data~\cite{Fablet2021}, or alternates data assimilation with the training of a surrogate model~\cite{Brajard2020}.
Variational assimilation can also be carried out in the latent space of an autoencoder, which restricts the search to states that the training data represent~\cite{Cleary2025}.

All of these approaches can be viewed as approximations of one posterior distribution of initial states~\cite{Stuart2010}.
This view has been adopted, for example, to infer the forcing of inertial particles from limited trajectory measurements, where the forcing is reconstructed by adjoint-based optimization and, for noisy measurements, its distribution is sampled by Hamiltonian Monte Carlo~\cite{DominguezVazquez2025pof}.
A network trained on simulated pairs learns which initial states are typical of the flow, that is, a statistical prior, and approximates a summary of the posterior, but its output is not required to satisfy the governing equations at the time of reconstruction.
Adjoint-variational data assimilation, often called 4DVar, enforces the Navier--Stokes equations as a dynamical constraint and searches for an initial state whose evolution reproduces the observation~\cite{Dimet1986_4dvar,courtier1997use,WangZaki2021}; without a prior, it retains only the likelihood.
Comparing the two is therefore not a contest between data and physics, but a comparison of two incomplete approximations of the same posterior.

Because the two approaches retain complementary factors, several studies have combined them.
\citet{zaki2021prfaps} argued that the first guess of 4DVar should be constructed from the known characteristics of the initial state, since the result of the optimization depends on where it starts.
Learned estimates have since served as first guesses for 4DVar in two-dimensional Kolmogorov flow~\cite{Frerix2021} and in three-dimensional isotropic turbulence~\cite{Weyrauch2025}, and preconditioning the adjoint gradient with spectral kernels has accelerated the assimilation of sparse observations in decaying and forced two-dimensional turbulence~\cite{Ke2026}.
These studies demonstrate that the combination is effective.
That a prior stabilizes an ill-posed inversion at the cost of a bias toward the prior is a classical result of regularization theory~\cite{engl1996regularization}.
What remains unclear for turbulent flows is which part of the initial state the prior must supply, and how a learned first guess supplies it in an optimization that contains no explicit regularization.
A learned first guess may help in two ways: by avoiding spurious local minima of a nonconvex cost, or by selecting among nearly degenerate minimizers of a cost that is flat along many directions.
The present work isolates the second, separates the roles of the first guess and of the preconditioning, which appear together in earlier work, and diagnoses both with the singular values of the forward map.
We seek to explain (i) why each source of information falls short on its own, in terms of the singular values of the forward map and the statistics of the learned estimator; (ii) how much of the initial state the combination recovers relative to a linearized estimate of the information that the observation retains; and (iii) whether the terminal residual of the combination can tell, without access to the truth, when the learned prior does not apply.
We address these questions in twin experiments of freely decaying two-dimensional turbulence, in which the true initial state, the observation, and the forward dynamics are all known and the tangent map of the dynamics can be computed in full.

The rest of the paper is structured as follows.
In Sec.~\ref{sec:formulation}, we describe the flow and the dataset, formulate the reconstruction as a Bayesian inverse problem, and introduce the data-driven, physics-based, and hybrid estimators.
Section~\ref{sec:results} compares the three estimators, relates their errors to the singular values of the tangent map, and examines initial states outside the training distribution.
The implications and limitations are discussed in Sec.~\ref{sec:discussion}, and conclusions are provided in Sec.~\ref{sec:conclusions}.

\section{Problem formulation and methods}
\label{sec:formulation}

\begin{figure}[H]
\centering
\includegraphics[width=0.9\linewidth]{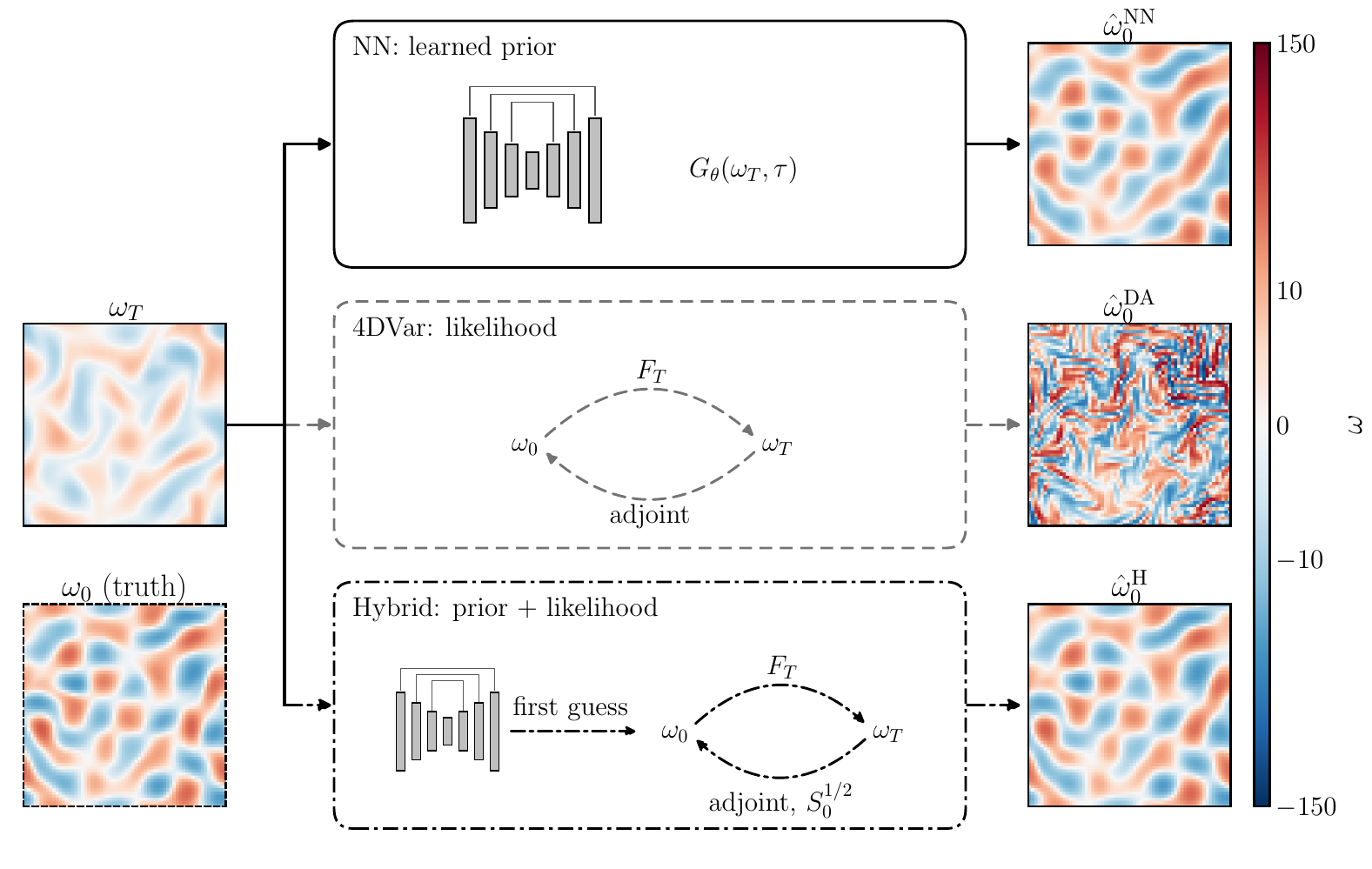}
\caption{Schematic of the three estimators of the initial vorticity \(\omega_0\) from an observation \(\omega_T\).
The data-driven estimate (NN) evaluates a network trained on simulated pairs \((\omega_0,\omega_T)\), which supplies a statistical prior.
The physics-based estimate (4DVar) iterates forward and adjoint integrations of the Navier--Stokes equations to fit the observation.
The hybrid starts 4DVar from the network estimate and preconditions its corrections with the mean spectrum of the training initial states.
The fields are from one test initial state.}
\label{fig:overview}
\end{figure}

Comparing the sources of information behind the three estimators of Fig.~\ref{fig:overview} requires a setting in which the answer is known and a framework in which the difference between the sources can be stated precisely.
We therefore pose the problem as twin experiments in a flow small enough for the true initial state, the forward map, and its full tangent map to be available (Sec.~\ref{sec:flow}).
The reconstruction is then formulated as Bayesian inference (Sec.~\ref{sec:bayes}), which separates the information carried by the observation from the information that must be supplied by a prior, and which suggests how the quality of a reconstruction should be judged.
In this framework, the three estimators are different approximations of the same posterior distribution: a network that learns the prior from data (Sec.~\ref{sec:nn}), adjoint-variational data assimilation that enforces the dynamics without a prior (Sec.~\ref{sec:da}), and a hybrid that combines the two (Sec.~\ref{sec:hybrid}).

\subsection{Flow configuration and dataset}
\label{sec:flow}

The test problem must retain the two mechanisms that make backward reconstruction difficult, the viscous loss of small scales and the finite-time amplification of perturbations at the energetic scales by the nonlinear dynamics, while remaining small enough for every quantity of interest to be computed.
Freely decaying two-dimensional turbulence on a coarse periodic grid, with the parameters of Table~\ref{tab:flow}, meets both requirements.
\begin{table}[H]
\caption{Flow and dataset parameters. Middle: means over the 100 test fields at time \(t\). Bottom: means over eight test initial states of the largest singular value \(s_{\max}\) of the tangent map of \(F_T\) in the energy norm and of the growth rate \(\lambda_T=\ln s_{\max}/T\), computed for each state before averaging (in the vorticity norm, the mean \(s_{\max}\) is 6.5, 12.2, 15.3, and 14.9). Here \(U\) is the root-mean-square velocity, \(\eta_K\) the Kolmogorov length, and \(k_{\max}\) the largest resolved wavenumber.}
\label{tab:flow}
\begin{ruledtabular}
\begin{tabular}{lcccc}
Grid & \multicolumn{4}{c}{\(64\times64\) on \([0,1]^2\)} \\
\(\nu\), \(\Delta t\) & \multicolumn{4}{c}{\(10^{-3}\), \(10^{-3}\)} \\
Horizons \(T\) & \multicolumn{4}{c}{0.2, 0.5, 0.8, 1.0, 1.2, 1.4, 1.6, 1.8, 2.0} \\
Initial states (train/validation/test) & \multicolumn{4}{c}{4410 / 490 / 100} \\
\hline
\(t\) & 0 & 0.5 & 1 & 2 \\
\hline
\(U L/\nu\) (\(L=1\)) & 361 & 255 & 197 & 143 \\
\(U\ell/\nu\), \(\ell=(E/Z)^{1/2}\) & 13.0 & 10.3 & 9.4 & 9.1 \\
\(1/\omega_{\mathrm{rms}}\) & 0.10 & 0.16 & 0.24 & 0.45 \\
\(k_{\max}\eta_K\) & 2.01 & 2.53 & 3.13 & 4.25 \\
\hline
\(T\) & 0.2 & 0.5 & 1 & 2 \\
\hline
\(s_{\max}\) (energy norm) & 2.5 & 4.9 & 7.8 & 11.1 \\
\(\lambda_T\) & 4.6 & 3.2 & 2.1 & 1.2 \\
\end{tabular}
\end{ruledtabular}
\end{table}

We consider unforced incompressible flow on the periodic square \([0,1]^2\), governed by
\begin{equation}
    \partial_t\mathbf{u}+\mathbf{u}\cdot\nabla\mathbf{u}=-\nabla p+\nu\nabla^2\mathbf{u},\qquad \nabla\cdot\mathbf{u}=0,
    \label{eq:ns}
\end{equation}
where \(\mathbf{u}=(u,v)\) is the velocity, \(p\) the kinematic pressure, and \(\nu\) the kinematic viscosity.
We work with the scalar vorticity \(\omega=\partial_x v-\partial_y u\), which satisfies
\begin{equation}
    \partial_t\omega+\mathbf{u}\cdot\nabla\omega=\nu\nabla^2\omega,\qquad
    \mathbf{u}=\nabla^\perp\psi\equiv(\partial_y\psi,-\partial_x\psi),\qquad
    -\nabla^2\psi=\omega,
    \label{eq:vort}
\end{equation}
with \(\psi\) the streamfunction.
The forward map
\begin{equation}
    \omega_T=F_T(\omega_0)
    \label{eq:forward}
\end{equation}
denotes the solution of the discretized equations at time \(T\) from the initial vorticity \(\omega_0\), and the reconstruction problem is to invert it, that is, to estimate \(\omega_0\) from \(\omega_T\).

\begin{figure}[H]
\centering
\includegraphics[width=0.9\linewidth]{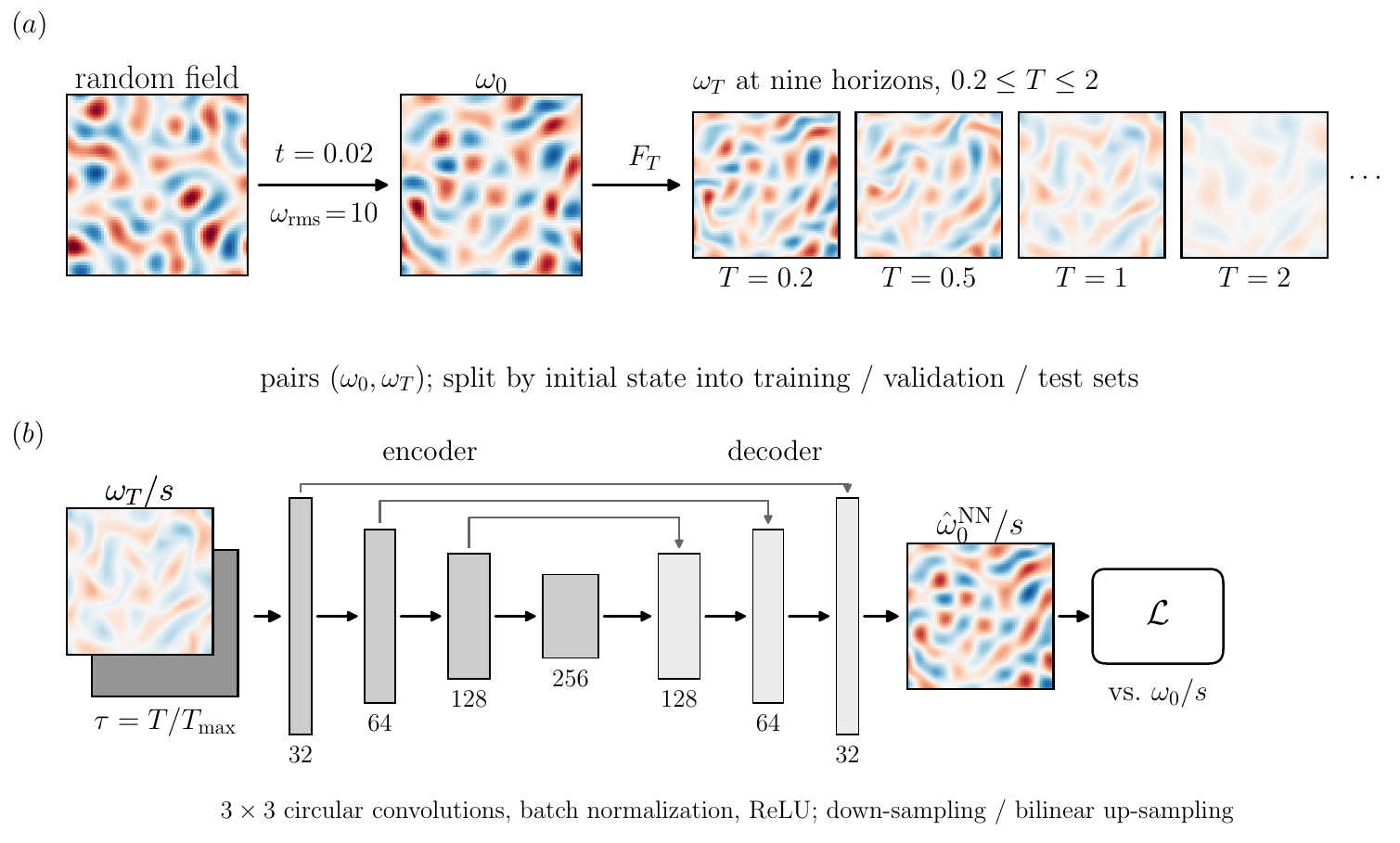}
\caption{(a) Generation of the dataset; the random field is an illustrative sample. (b) Architecture of the network \(G_\theta\), with channel numbers and skip connections (gray). Fields share a linear color scale at \(\pm\max|\omega_0|\).}
\label{fig:methods}
\end{figure}

The data-driven estimate needs many examples of initial states and their later observations.
The generation of this dataset and the network trained on it are summarized in Fig.~\ref{fig:methods}.

Initial conditions are sampled from random streamfunctions with spectral envelope \(\exp[-(|\bk|-k_p)^2/2]\), peak wavenumber \(k_p=4\), and zero mean.
Each field is advanced over a short time \(t=0.02\), about one fifth of the initial eddy turnover time, to remove the artificial phase structure of the random field, and then rescaled so that \(\omega_0\) has a prescribed root-mean-square value \(\omega_{\mathrm{rms}}=10\).
For the viscosity adopted, this amplitude sets the Reynolds number of the initial states, and the dissipative scales remain resolved on the grid at all times (Table~\ref{tab:flow}).
Each initial state is integrated to nine horizons between \(T=0.2\) and 2, and the pairs \((\omega_0,\omega_T)\) form the dataset.
The dataset is split by initial state into training, validation, and test sets, so that no initial state in the test set is seen during training.

Because every reconstruction is judged against a known truth, the discretization must above all be consistent between the generation of the data and the reconstruction.
Equations~\eqref{eq:ns} are discretized on a uniform \(64\times64\) grid, with the numerical parameters listed in Table~\ref{tab:flow}.
The nonlinear term is evaluated with second-order central differences and advanced with the forward Euler scheme, and the viscous term is treated with the Crank--Nicolson scheme in Fourier space, using the modified wavenumbers of the second-order Laplacian.
Incompressibility is enforced by a pressure projection, and the vorticity is obtained from the velocity by the finite-difference curl.
Halving the time step changes the terminal fields by less than 0.3\%, and refining the grid to \(256^2\) converges at second order.
All experiments are twin experiments: the observations are generated, and every reconstruction is evaluated, with the same discretization, so the remaining discretization error does not enter the reconstruction errors.

The resulting flow contains both difficulties of backward reconstruction (Table~\ref{tab:flow}).
The Reynolds number based on the root-mean-square velocity and the domain size decreases by a factor of about 2.5 over the longest horizon, and the Reynolds number based on the length \(\ell=(E/Z)^{1/2}\), with \(E\) and \(Z\) the mean energy and enstrophy, remains of order ten, so viscosity acts strongly on all but the largest scales.
At the same time, over horizons between 2 and 20 initial eddy turnover times, the largest perturbations grow by up to an order of magnitude in the energy norm.
This amplification is moderate, and it slows as the flow decays: the growth rate \(\lambda_T\) of the largest perturbation decreases from 4.6 at \(T=0.2\) to 1.2 at \(T=2\).

\subsection{Reconstruction as Bayesian inference}
\label{sec:bayes}
\label{sec:tangent}

Since many initial states reproduce the observation to within practical tolerance (Sec.~\ref{sec:intro}), any reconstruction combines the observation with information from elsewhere, and the estimate depends on how the two are weighted.
Bayes' rule makes this division explicit.
The information about \(\omega_0\) that is available after the observation is contained in the posterior distribution
\begin{equation}
    p(\omega_0\mid\omega_T)\;\propto\;p(\omega_T\mid\omega_0)\,p(\omega_0).
    \label{eq:bayes}
\end{equation}
The likelihood carries the dynamics: for an observation uncertainty of standard deviation \(\sigma\), it is proportional to \(\exp[-\|F_T(\omega_0)-\omega_T\|^2/2\sigma^2]\), and it is the only place where the Navier--Stokes equations enter.
The prior \(p(\omega_0)\) carries the statistics of the flows that one expects to encounter; here it is the distribution from which the dataset was drawn.

How much the prior matters depends on how sharply the likelihood constrains \(\omega_0\), that is, on how strongly a change of the initial state is seen in the observation.
For small changes, this is measured by the tangent map \(\mathbf{M}_T=\partial F_T/\partial\omega_0\), evaluated at the true initial state, which maps an infinitesimal perturbation \(\delta\omega_0\) to the perturbation \(\delta\omega_T=\mathbf{M}_T\,\delta\omega_0\) of the observation.
With the singular value decomposition \(\mathbf{M}_T=\mathbf{U}\,\mathrm{diag}(s_i)\,\mathbf{V}^{\top}\) in the vorticity norm, a perturbation along the right singular vector \(\mathbf{v}_i\) changes \(\omega_T\) by \(s_i\) times its own amplitude, so directions with small \(s_i\) are weakly observable, and along them the posterior retains the spread of the prior.
The singular values span more than eight orders of magnitude for \(T\ge0.5\), and at \(T\ge1\) about half or more of them fall below the accuracy floor of their computation and cannot be distinguished from zero (Sec.~\ref{sec:res_observability}), so for any realistic \(\sigma\) the likelihood is, in the tangent-linear approximation, flat along most small-scale directions of \(\omega_0\), and these directions must be supplied by the prior.
Since the Gauss--Newton Hessian of the normalized terminal misfit in Eq.~\eqref{eq:cost} is \(\mathbf{M}_T^{\top}\mathbf{M}_T/\|\omega_T\|_2^2\), with eigenvalues \(s_i^2/\|\omega_T\|_2^2\) and eigenvectors \(\mathbf{v}_i\), this analysis is the Hessian analysis that has been used to determine which components of the forcing of inertial particles can be inferred from limited trajectory measurements~\cite{DominguezVazquez2025pof} and which flow structures in turbulent channel flow are observable from wall data~\cite{wang2022observable}.
In the computations, the \(4096\times4096\) matrix \(\mathbf{M}_T\) is assembled column by column by central differences of \(F_T\) with a relative step of \(10^{-6}\), whose accuracy floor is about \(10^{-7}\) in \(s_i\).
As a reference that isolates viscous decay, the singular values of the viscous term alone are the decay factors of the individual Fourier modes under the discrete viscous operator over the horizon.

Each of the three estimators of Fig.~\ref{fig:overview} retains a different part of Eq.~\eqref{eq:bayes}, and what it leaves out predicts where it errs.
A network trained on the mean-square distance to \(\omega_0\) approximates the conditional mean \(\mathbb{E}[\omega_0\mid\omega_T]\), which minimizes the expected squared error over the training distribution.
It uses both factors of Eq.~\eqref{eq:bayes}, but only through samples: the dynamics enter through the training pairs and are not enforced at the time of reconstruction.
Two consequences follow.
First, components of \(\omega_0\) that the observation does not resolve are attenuated toward their prior mean of zero.
Second, because \(F_T\) is nonlinear, the conditional mean is not mapped onto the observation, \(F_T(\mathbb{E}[\omega_0\mid\omega_T])\neq\omega_T\), and the mismatch grows with the posterior spread.
4DVar without a prior, in contrast, maximizes the likelihood alone, and along the weakly observable directions nothing determines where it ends.
The hybrid restores the prior in 4DVar through its first guess and its preconditioning.

The two factors of Eq.~\eqref{eq:bayes} suggest two criteria for the quality of a reconstruction \(\hat{\omega}_0\).
Its distance from the true past tests the information supplied beyond the observation, and its ability to reproduce the observation when advanced in time tests its consistency with the likelihood, and hence with the dynamics.
We measure them by the initial-state error and the terminal residual,
\begin{equation}
    e_0=\frac{\|\hat{\omega}_0-\omega_0\|_2}{\|\omega_0\|_2},\qquad
    r_T=\frac{\|F_T(\hat{\omega}_0)-\omega_T\|_2}{\|\omega_T\|_2}.
    \label{eq:metrics}
\end{equation}
The first requires the truth and is available only in twin experiments; the second is available in any application, which makes it the natural diagnostic when the truth is unknown (Sec.~\ref{sec:res_ood}).
From the discussion above, the network is expected to do well in \(e_0\) and poorly in \(r_T\), and 4DVar without a prior the reverse.
Section~\ref{sec:results} examines whether this is the case, and whether the hybrid can do well in both.

\subsection{Data-driven estimate}
\label{sec:nn}

The data-driven estimate learns the posterior from the dataset alone.
Its prior is that of the training data, the dynamics enter only through the training pairs, and no equation is solved at the time of reconstruction, which therefore costs a single evaluation of the network.
The estimate is obtained from a convolutional network \(G_\theta\) with parameters \(\theta\),
\begin{equation}
    \hat{\omega}_0^{\mathrm{NN}}/s=G_\theta\bigl(\omega_T/s,\;\tau\bigr),\qquad \tau=T/T_{\max},
    \label{eq:nn}
\end{equation}
where \(s=20\) is a fixed vorticity scale and \(T_{\max}=2\).
The input consists of two channels on the \(64\times64\) grid, the scaled observation and a constant channel equal to the normalized horizon \(\tau\), so that a single network serves all horizons.

The architecture must relate the observation to the initial state across scales.
Over the horizon, the energetic vortices move and merge, which requires a receptive field comparable to the domain, whereas the estimate must also be represented at the grid scale.
The U-Net architecture~\cite{Ronneberger2015} meets both needs [Fig.~\ref{fig:methods}(b)]: an encoder of four resolution levels with 32, 64, 128, and 256 channels, a decoder that restores the resolution by bilinear upsampling, and skip connections that pass the encoder features at each level to the decoder.
Each encoder and decoder level contains a block of two \(3\times3\) convolutions with circular padding, consistent with the periodic domain, each followed by batch normalization and a rectified linear activation.
Downsampling uses \(2\times2\) max pooling with stride 2.
At each decoder stage, bilinear upsampling is followed by a \(1\times1\) convolution that halves the channel count before concatenation with the corresponding encoder features.
A final \(1\times1\) convolution maps the 32 channels to one output channel, with no output activation.
Each network has \(1\,799\,105\) trainable parameters.

A network trained on the pointwise mean-square error alone approximates the conditional mean, which averages over all initial states consistent with the observation and is therefore smooth at the scales that the observation does not determine.
To retain more of the spectral content of \(\omega_0\), auxiliary terms were added to the loss, and the parameters are obtained by minimizing, over the training pairs,
\begin{equation}
    \mathcal{L} = \mathcal{L}_{\mathrm{MSE}} + \lambda_\nabla \mathcal{L}_{\nabla}
    + r(e)\bigl[\lambda_{\mathrm{shape}}\mathcal{L}_{\mathrm{shape}}
    + \lambda_{\mathrm{frac}}\mathcal{L}_{\mathrm{frac}}
    + \lambda_{\mathrm{phase}}\mathcal{L}_{\mathrm{phase}}
    + \lambda_E\mathcal{L}_E\bigr],
    \label{eq:loss}
\end{equation}
where \(\mathcal{L}_{\mathrm{MSE}}\) is the pointwise mean-square error between \(\hat{\omega}_0^{\mathrm{NN}}/s\) and \(\omega_0/s\), and \(\mathcal{L}_{\nabla}\) is the corresponding error of the finite-difference gradients.
The terms \(\mathcal{L}_{\mathrm{shape}}\), \(\mathcal{L}_{\mathrm{frac}}\), and \(\mathcal{L}_{\mathrm{phase}}\) penalize differences in the normalized spectrum, in the fraction of enstrophy at small scales, and in the field band-pass filtered to \(0.4\,k_{\max}\le|\bk|\le0.75\,k_{\max}\), and \(\mathcal{L}_E\) penalizes the difference in total enstrophy.
The weights are \(\lambda_\nabla=0.02\), \(\lambda_{\mathrm{shape}}=\lambda_{\mathrm{frac}}=\lambda_{\mathrm{phase}}=0.03\), and \(\lambda_E=0.05\), and the factor \(r(e)\) increases linearly from zero to one between epochs 20 and 40 of the training.
Training uses the Adam optimizer with batch size 32 and learning rate \(10^{-3}\) for 80 epochs.
A network trained with \(\mathcal{L}_{\mathrm{MSE}}\) alone reaches nearly the same initial-state error and terminal residual as one trained with the full loss, so the interpretation of the estimate as an approximation of the conditional mean (Sec.~\ref{sec:bayes}) applies to both.
The data-driven estimate \(\hat{\omega}_0^{\mathrm{NN}}\) is the mean of the outputs of five networks that differ only in the random seed of training.

\subsection{Adjoint-variational data assimilation}
\label{sec:da}

The physics-based estimate takes the opposite approach: it uses no training data and enforces the Navier--Stokes equations at the time of reconstruction.
It seeks the initial state whose evolution best reproduces the observation, that is, the minimizer of the terminal misfit
\begin{equation}
    \mathcal{J}(\omega_0)=\frac{1}{2}\,\frac{\|\omega(\cdot,T)-\omega_T\|_2^2}{\|\omega_T\|_2^2},
    \label{eq:cost}
\end{equation}
where \(\omega(\cdot,T)=F_T(\omega_0)\) is the solution of Eq.~\eqref{eq:vort} from the initial condition \(\omega_0\).
Since the equations are imposed exactly, this is strong-constraint 4DVar~\cite{Dimet1986_4dvar,courtier1997use}.
Without a background term, \(\mathcal{J}\) is proportional to the negative logarithm of the likelihood, and its minimizer is a maximum-likelihood estimate.

The cost depends on all 4096 values of \(\omega_0\), and its gradient is obtained, whatever the number of unknowns, from a single backward integration of the adjoint vorticity \(\omega^\dagger(\mathbf{x},t)\).
Linearizing Eq.~\eqref{eq:vort} about the trajectory \(\omega(\mathbf{x},t)\), the perturbation \(\omega'\) satisfies
\(\partial_t\omega'+\mathbf{u}\cdot\nabla\omega'+\mathbf{u}'\cdot\nabla\omega=\nu\nabla^2\omega'\), with \(\mathbf{u}'=\nabla^\perp(-\nabla^2)^{-1}\omega'\).
Taking the inner product with \(\omega^\dagger\), integrating by parts over the periodic domain and over \([0,T]\), and using \(\nabla\cdot\mathbf{u}=0\) yields the adjoint equation
\begin{equation}
    -\partial_t\omega^\dagger-\mathbf{u}\cdot\nabla\omega^\dagger
    =\nu\nabla^2\omega^\dagger+(-\nabla^2)^{-1}\bigl(\nabla^\perp\omega^\dagger\cdot\nabla\omega\bigr),
    \qquad
    \omega^\dagger(\mathbf{x},T)=\frac{\omega(\mathbf{x},T)-\omega_T(\mathbf{x})}{\|\omega_T\|_2^2},
    \label{eq:adjoint}
\end{equation}
and the gradient \(\nabla_{\omega_0}\mathcal{J}=\omega^\dagger(\mathbf{x},0)\).
The adjoint equation is integrated backward in time from the terminal misfit and requires the forward trajectory \(\omega(\mathbf{x},t)\), so each gradient costs one forward and one adjoint integration.

The structure of Eq.~\eqref{eq:adjoint} shows why the gradient itself is blind to the small scales of the initial state.
In backward time, its viscous term is diffusive, so the adjoint field, and with it the gradient, loses its small-scale content over the horizon in the same way as the forward field; this is the gradient-side expression of the loss of small-scale information discussed in Sec.~\ref{sec:intro}.
Its last term couples the adjoint field to the vorticity gradients of the forward trajectory and is responsible for the amplification of perturbations at the energetic scales.
In the computations, the gradient is the exact discrete adjoint of the solver, of which Eq.~\eqref{eq:adjoint} is the continuous counterpart, obtained by reverse-mode automatic differentiation in double precision.
A Taylor test confirms that the ratio of the actual to the predicted change of \(\mathcal{J}\) converges to one as the perturbation amplitude decreases.
In 4DVar, the control vorticity is mapped to a divergence-free initial velocity by inverting the Fourier symbol of the discrete curl.

Because the likelihood is flat along most small-scale directions (Sec.~\ref{sec:bayes}), the minimizer that an optimization reaches depends on where it starts and on the metric in which its corrections are measured.
We make both choices explicit through the control-variable transform~\cite{Courtier1994}
\begin{equation}
    \omega_0=\omega_{\mathrm{fg}}+\mathcal{F}^{-1}\bigl[p(\bk)\,\mathcal{F}[\chi]\bigr],\qquad \chi=0\ \text{initially},
    \label{eq:cvt}
\end{equation}
where \(\mathcal{F}\) is the discrete Fourier transform, \(\omega_{\mathrm{fg}}\) is the first guess, and the real, even weight \(p(\bk)\) sets the metric of the corrections.
The cost is minimized over \(\chi\) with the limited-memory BFGS method.
The gradient with respect to the control variable is \(\nabla_\chi\mathcal{J}=\mathcal{F}^{-1}[p(\bk)\,\mathcal{F}[\omega^\dagger(\cdot,0)]]\), so the weight rescales each Fourier component of the adjoint gradient and thereby decides which scales the optimization corrects most.
\citet{Ke2026} showed that preconditioning the adjoint gradient with analytic spectral kernels, a power law of \(|\bk|\) or an exponential damping \(\exp(-\beta|\bk|^2)\), with parameters chosen by a scan, accelerates adjoint assimilation of two-dimensional turbulence considerably; in the hybrid of Sec.~\ref{sec:hybrid}, the weight is instead taken from the statistics of the training data.
The physics-based estimate \(\hat{\omega}_0^{\mathrm{DA}}\) makes the simplest choices that involve no training data: the first guess is the observation itself, \(\omega_{\mathrm{fg}}=\omega_T\), and \(p(\bk)=|\bk|\), which is equivalent to optimizing the initial velocity~\cite{WangZaki2021}.
We report this estimate after 400 iterations; further iterations lower the terminal residual and raise the initial-state error (Sec.~\ref{sec:res_observability}).

\subsection{Hybrid estimate}
\label{sec:hybrid}

The two estimates are complementary: the network supplies the prior that 4DVar lacks, and 4DVar enforces the dynamics that the network respects only on average.
The hybrid estimate \(\hat{\omega}_0^{\mathrm{H}}\) combines them through the two choices that Eq.~\eqref{eq:cvt} leaves open.
Its first guess is the data-driven estimate, \(\omega_{\mathrm{fg}}=\hat{\omega}_0^{\mathrm{NN}}\), and its weight is \(p(\bk)=S_0(\bk)^{1/2}\), where \(S_0(\bk)\) is the mean power of Fourier mode \(\bk\) of the vorticity, that is, the mean enstrophy spectrum, over the initial states of the training and validation sets; we refer to \(S_0\) as the climatological spectrum.
The cost function is otherwise unchanged and contains no background term, and we report the estimate after 2000 iterations.

The prior thus enters the hybrid in two places.
The first guess places the search near the conditional mean, and the weight acts as a preconditioner whose covariance is the climatological spectrum, as in the control-variable transform of operational 4DVar~\cite{Courtier1994}.
Because the problem is severely ill-conditioned, the iterations resolve the strongly observed directions first, and the weakly observed directions remain close to the first guess for a finite number of iterations; the iteration count then acts as a regularization parameter, as in iterative methods for ill-posed problems~\cite{hansen1998rank,engl1996regularization}.
With the weight \(S_0^{1/2}\), corrections along the weakly observed small scales are in addition scaled to their typical amplitude.
The weight was selected among \(p=S_0^{\gamma}\) with \(\gamma\in\{0,0.25,0.5,0.75\}\) and \(p=|\bk|\), by the mean initial-state error on validation initial states at \(T=1\) and \(T=2\).
The exponent \(\gamma=0.5\) gives the lowest error, \(\gamma=0.25\) and 0.75 are close to it, and \(\gamma=0\) and the velocity metric are markedly worse, so \(S_0^{1/2}\), which corresponds to the climatological covariance, is a natural choice rather than a sharp optimum.
The combination adds little to the cost of 4DVar, since one evaluation of the network is negligible compared with one iteration, which requires one forward and one adjoint integration.

\section{Results}
\label{sec:results}

We first examine each source of information on its own (Sec.~\ref{sec:res_single}) and then ask why each falls short.
For 4DVar, the observation leaves most small-scale directions of the initial state undetermined (Sec.~\ref{sec:res_observability}); for the network, the estimate is not consistent with the observation from which it was computed (Sec.~\ref{sec:res_dynamics}).
These two diagnoses motivate the combination, whose accuracy is examined in Sec.~\ref{sec:res_hybrid}, and whose reliance on the training data is tested in Sec.~\ref{sec:res_ood}.

\subsection{Reconstruction from a single source of information}
\label{sec:res_single}

\begin{figure}[H]
\centering
\includegraphics[width=0.72\linewidth]{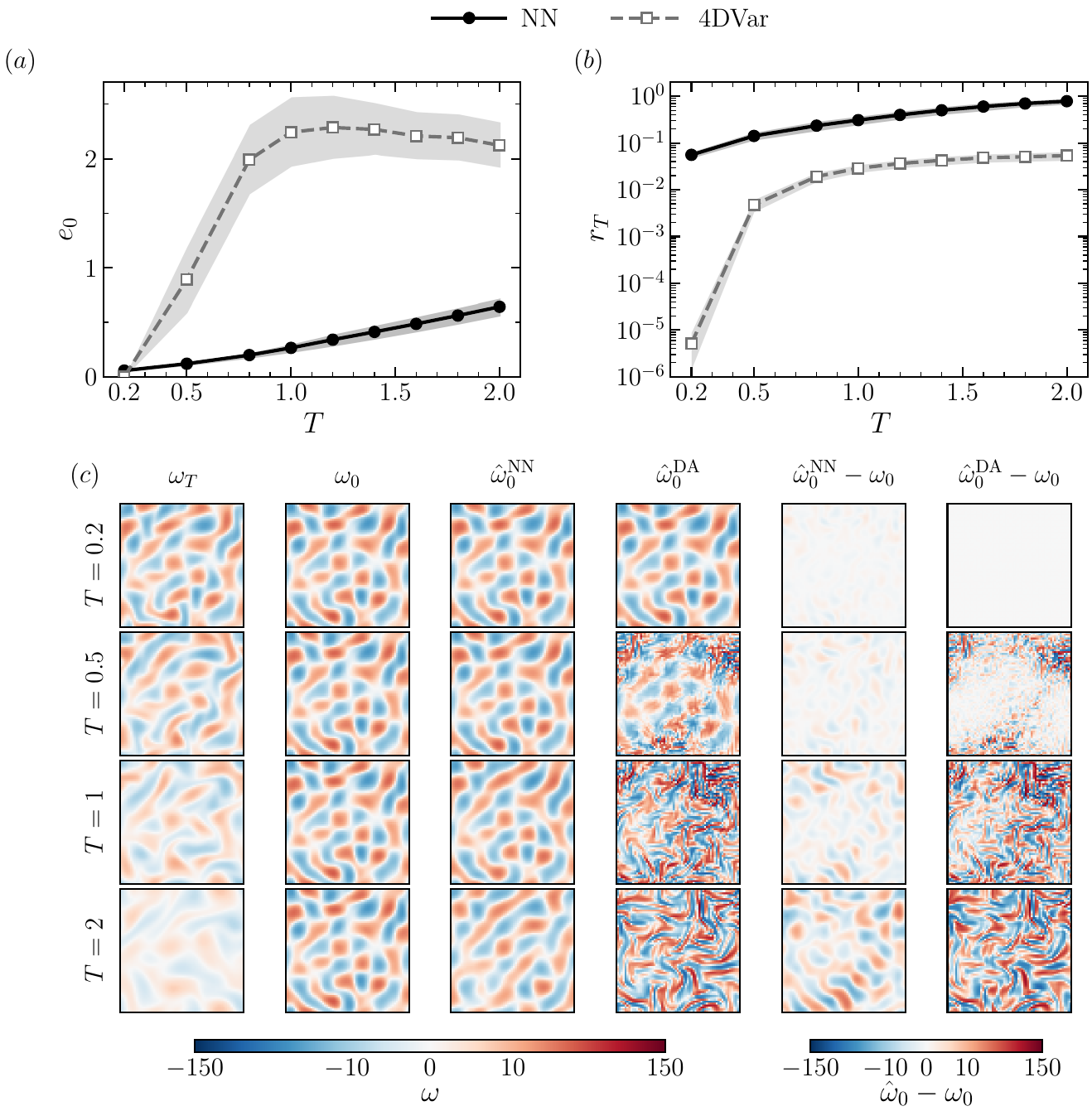}
\caption{Reconstruction from a single source of information.
(a) Initial-state error \(e_0\) and (b) terminal residual \(r_T\) of the data-driven estimate (NN; black solid line, filled circles) and the physics-based estimate (4DVar; gray dashed line, open squares). Symbols and bands show means and one standard deviation over the same 100 test initial states.
(c) Observation, true initial state, NN and 4DVar estimates, and their signed errors for one initial state at \(T=0.2\), 0.5, 1, and 2. Fields occupy the periodic unit square. Across all horizons, vorticity fields share one symmetric asinh color scale and errors another, both with linear width 5 and limits \(\pm150\). Colorbar ticks give physical values, and no values are clipped.
}
\label{fig:single_source}
\end{figure}

Section~\ref{sec:bayes} anticipates that each single-source estimate favors one of the two criteria, and Fig.~\ref{fig:single_source} confirms that it does.
In the initial-state error [Fig.~\ref{fig:single_source}(a)], the two estimates agree only at the shortest horizon.
At \(T=0.2\), the observation still retains most of the small scales, and the physics-based estimate is nearly exact and well ahead of the network.
As the horizon grows, the two diverge: the network error grows smoothly and remains below 0.7, whereas for \(T\ge0.8\) the error of 4DVar exceeds 2, so that its estimate is further from \(\omega_0\) than the zero field is.

The terminal residual orders the two methods the other way [Fig.~\ref{fig:single_source}(b)].
4DVar reproduces the observation to within a few percent at all horizons, whereas the network estimate, advanced with the solver, misses it by 5.6\% at \(T=0.2\) and by 78\% at \(T=2\).
Its growth with \(T\) is consistent with the growing posterior spread anticipated in Sec.~\ref{sec:bayes}.

The fields in Fig.~\ref{fig:single_source}(c) show where the two errors reside.
The network estimate reproduces the large vortices of \(\omega_0\) and loses fine detail as \(T\) grows, and its spectrum falls below the true spectrum at small scales (Sec.~\ref{sec:res_hybrid}).
At \(T=0.5\), the physics-based estimate contains the same large vortices but adds intense small-scale structures that are absent from \(\omega_0\); at \(|\bk|=10\), its spectrum exceeds the true one by one to two orders of magnitude.
At \(T\ge1\), the spurious content also reaches the largest scales, where at \(|\bk|\le2\) the spectrum exceeds the true one by a factor of about eight at \(T=1\) and more at \(T=2\).
Neither estimator therefore recovers the past and reproduces the observation at the same time, and the next two subsections examine why.

\subsection{Observability of the initial state}
\label{sec:res_observability}

Why does 4DVar, which reproduces the observation, end so far from the true past?
Either the optimization has not converged, or the observation does not determine the initial state, and the optimization approaches one of many states that are equally consistent with it.
The evidence favors the second explanation.

Continuing the optimization does not help.
Over 2000 iterations at \(T=1\), the terminal residual decreases from 91\% to 0.4\% while the initial-state error increases monotonically from 0.99 to 2.9: the optimization finds initial states that reproduce the observation increasingly well while moving away from the true one, and it never improves on its first guess.
Changing the first guess, in contrast, changes the outcome.
At \(T=0.5\), starting from the observation, from the zero field, and from the network estimate gives initial-state errors that range over an order of magnitude, from 0.89 for the observation to 0.09 for the network estimate, with terminal residuals below 0.5\% in all three cases.
Since the observation is reproduced equally well in each case, it is the starting point, not the observation, that decides which past is reached.

To identify the directions of \(\omega_0\) that the observation leaves undetermined, we computed all singular values \(s_i\) of the tangent map (Sec.~\ref{sec:tangent}) at eight test initial states and \(T\in\{0.2,0.5,1,2\}\), together with those of the viscous term alone.

\begin{figure}[H]
\centering
\includegraphics[width=0.42\linewidth]{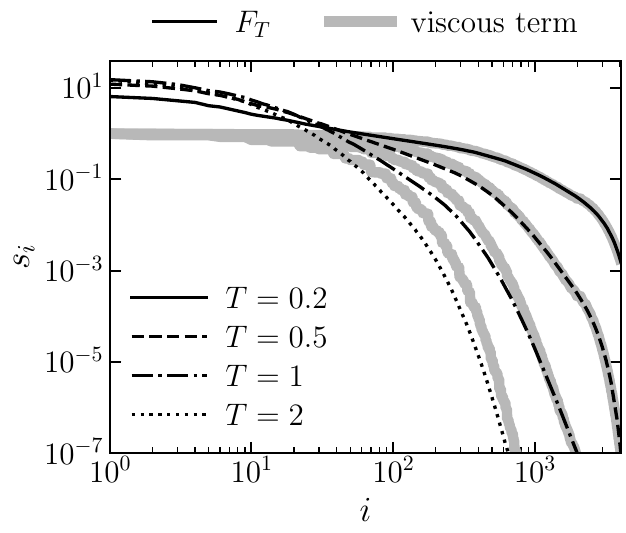}
\caption{Singular values \(s_i\) of the tangent map of \(F_T\) in the vorticity norm (black, horizons distinguished by line style) and of the viscous term alone (wide gray bands), with arithmetic means over eight test initial states. Values below the finite-difference accuracy floor \(10^{-7}\) are omitted.}
\label{fig:origin}
\end{figure}

The observation loses the small scales almost entirely through viscosity (Fig.~\ref{fig:origin}).
At \(T=1\), about 90\% of the directions have \(s_i<10^{-2}\), and their number agrees with that for the viscous term alone to within about 3\% at every horizon.
Over \(T=1\), viscous decay alone reduces every Fourier mode with \(|\bk|\gtrsim11\) by more than a factor of 100, and the weakest singular vectors are concentrated at these wavenumbers.
At the energetic scales, the picture is reversed: the 100 strongest directions lie near the spectral peak, \(|\bk|\approx5\), and the largest singular value reaches 15 in the vorticity norm at \(T=1\), whereas viscous decay alone never amplifies a perturbation.

The error of the physics-based estimate resides in these weakly observable directions.
At \(T=1\), the modes with \(|\bk|>10.8\) carry 71\% of the squared error of \(\hat{\omega}_0^{\mathrm{DA}}\) but only 0.16\% of the enstrophy of \(\omega_0\), and the split is similar at the other horizons.
In the tangent-linear sense, 4DVar without a prior has no information that determines these directions.
With the velocity metric, which weights corrections by \(|\bk|\), the iterations amplify them into the small-scale structures of Fig.~\ref{fig:single_source}(c); with the spectral preconditioning, the same first guess gives a much smaller error at \(T=0.5\) but still an error above 1 at \(T=2\) (Sec.~\ref{sec:res_hybrid}), so the spurious content reflects the metric as well as the missing prior.

A weakly observable direction is harmful only if the optimization can fill it with content that is atypical of the flow.
Whether a prior can help therefore depends on what the observation can still distinguish among typical states.
To test this, we randomized the phases of all Fourier modes with \(|\bk|\ge k_c\) while keeping their amplitudes, so that the perturbed initial state retains the true spectrum and remains statistically typical.
For \(k_c=12\), the perturbation carries about 4\% of \(\|\omega_0\|_2\), and its terminal image differs from \(\omega_T\) by about one to two percent on average, above the residuals that the hybrid reaches.
For \(k_c=16\), the difference falls below 0.3\%, comparable to or below those residuals.
At the residual level of the hybrid, the observation thus distinguishes typical alternatives at \(12\lesssim|\bk|\lesssim16\) but not at smaller scales, where the choice must come from the prior.
The small scales that 4DVar produces, whose spectrum exceeds the true one by orders of magnitude, are far from typical, and a prior can help by excluding them.

\subsection{Dynamical consistency of the network estimate}
\label{sec:res_dynamics}

The network has the opposite deficiency.
Its prior supplies typical large-scale content and attenuates the small scales that the observation lacks, but nothing in its training requires the estimate to reproduce the observation, and Sec.~\ref{sec:bayes} suggests that the conditional mean it approximates cannot.
If the shortcoming lies in the training, a natural remedy is to impose the equations there.
We fine-tuned one network at \(T=0.5\) and \(T=1\) with the additional loss term \(\lambda_f\|F_T(G_\theta(\omega_T))-\omega_T\|_2^2/\|\omega_T\|_2^2\), computed by differentiating through the solver, in the spirit of differentiable-solver training~\cite{Um2020,List2022}.
Even for \(\lambda_f=10\), the largest weight examined, the terminal residual at \(T=1\) falls only from 49\% to 32\%, still an order of magnitude above that of 4DVar, while the initial-state error rises by about 17\%.
This is expected from Sec.~\ref{sec:bayes}: the conditional mean is not mapped onto the observation, and a loss that retains the mean-square term pulls the estimate toward it.
In the present setting, enforcing the equations at the time of reconstruction is far more effective (Sec.~\ref{sec:res_hybrid}).

\begin{figure}[H]
\centering
\includegraphics[width=0.68\linewidth]{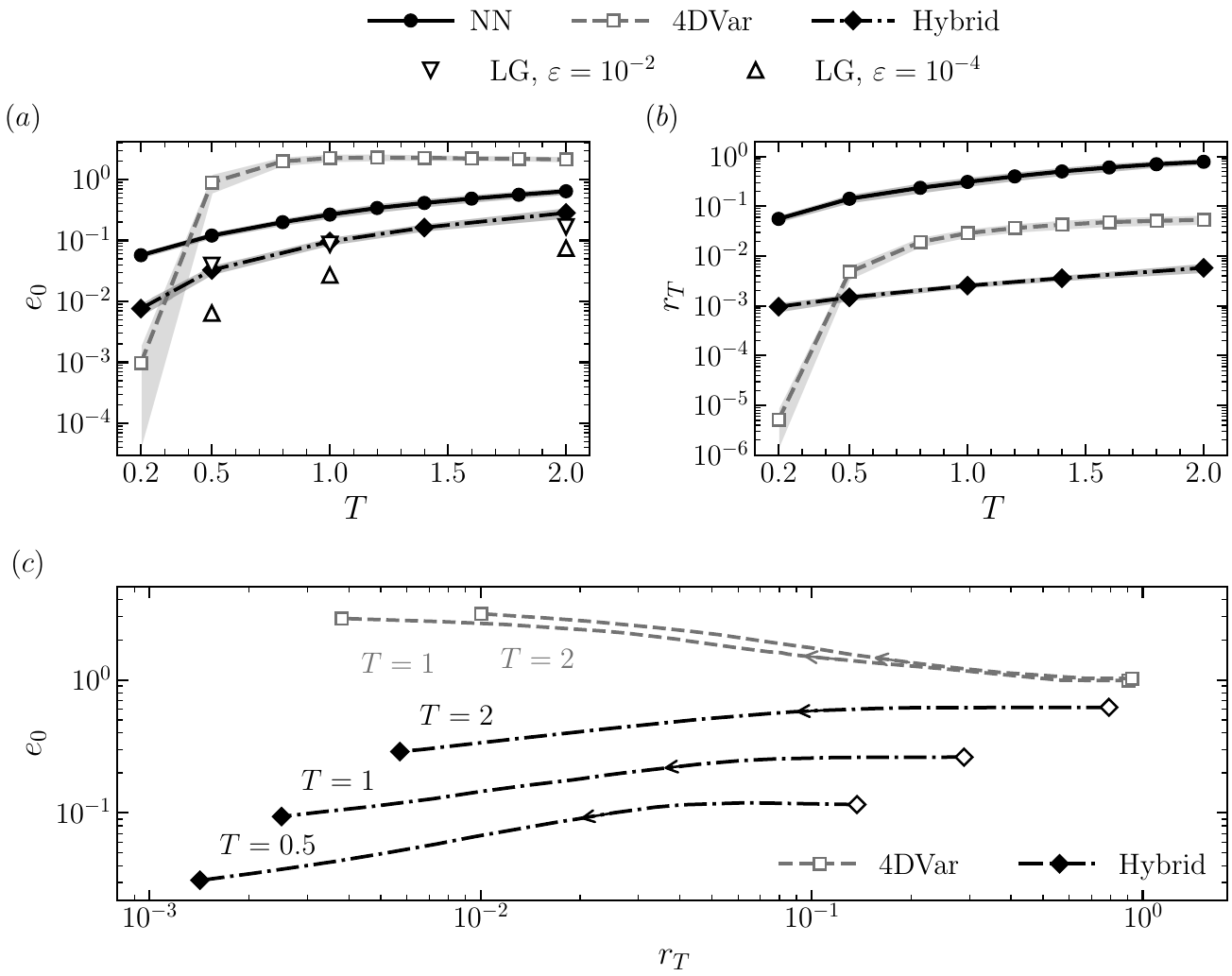}
\caption{Combination of statistical priors and dynamical constraints.
(a) Initial-state error \(e_0\) and (b) terminal residual \(r_T\), with method styles as in Fig.~\ref{fig:single_source} and the Hybrid shown by black dash-dotted lines and filled diamonds; means and one standard deviation over 100 paired test states.
Open downward and upward triangles in (a) are the errors of the linear-Gaussian (LG) reference estimator, Eq.~\eqref{eq:lg}, for an observation uncertainty \(\varepsilon=10^{-2}\) and \(10^{-4}\), respectively, over 16 states.
(c) Sampled objective-evaluation paths over those same 16 states: 4DVar at \(T=1,2\) (gray dashed) and Hybrid at \(T=0.5,1,2\) (black dash-dotted). Open and filled diamonds mark the Hybrid first guess and final estimate; squares mark the start and end of the 4DVar paths. The paths include line-search trials; arrows show their direction, and final symbols are the saved endpoints after 2000 iterations.}
\label{fig:hybrid}
\end{figure}

\subsection{Combination of statistical priors and dynamical constraints}
\label{sec:res_hybrid}

The two diagnoses point to the same remedy.
4DVar needs a prior to choose among the many pasts that are consistent with the observation (Sec.~\ref{sec:res_observability}), and the network estimate needs the equations to become consistent with the observation (Sec.~\ref{sec:res_dynamics}).
The hybrid of Sec.~\ref{sec:hybrid} provides both; it was computed at \(T=0.2\), 0.5, 1, 1.4, and 2, and its errors are compared with those of the single-source estimates in Fig.~\ref{fig:hybrid}.

The combination removes the trade-off.
At every horizon with \(T\ge0.5\), the hybrid reduces both errors [Figs.~\ref{fig:hybrid}(a) and \ref{fig:hybrid}(b)]: its initial-state error is two to four times below the network's and an order of magnitude below that of 4DVar without a prior, and its terminal residual is below that of 4DVar.
The improvement is systematic: for every one of the 100 test cases and every horizon, the hybrid ends with a lower initial-state error than the network estimate from which it starts.
Only at \(T=0.2\), where the observation retains enough small-scale information for 4DVar alone to recover \(\omega_0\) almost exactly, is the prior unnecessary, and the hybrid error lies between those of the two single-source methods.

The optimization paths explain why the same cost function, minimized from a different starting point and in a different metric, leads toward the truth rather than away from it.
Along the hybrid iterations, the initial-state error and the terminal residual decrease nearly together [Fig.~\ref{fig:hybrid}(c)], in contrast to the physics-based paths in the same panel.
The first guess already contains the energetic scales, and the preconditioning keeps corrections at small scales commensurate with their typical amplitudes, so reducing the misfit moves the estimate toward \(\omega_0\).
Apart from a slight initial rise at \(T=0.5\), the error decreases throughout the 2000 iterations.
The advantage does not come from the larger iteration budget: after 400 iterations, as many as for 4DVar, the hybrid with a weak background term (\(\lambda=10^{-4}\)) already has an error several times to an order of magnitude below that of 4DVar, whereas continuing 4DVar to 2000 iterations lowers its residual but raises its error further [Fig.~\ref{fig:hybrid}(c)].

\begin{figure}[H]
\centering
\includegraphics[width=0.8\linewidth]{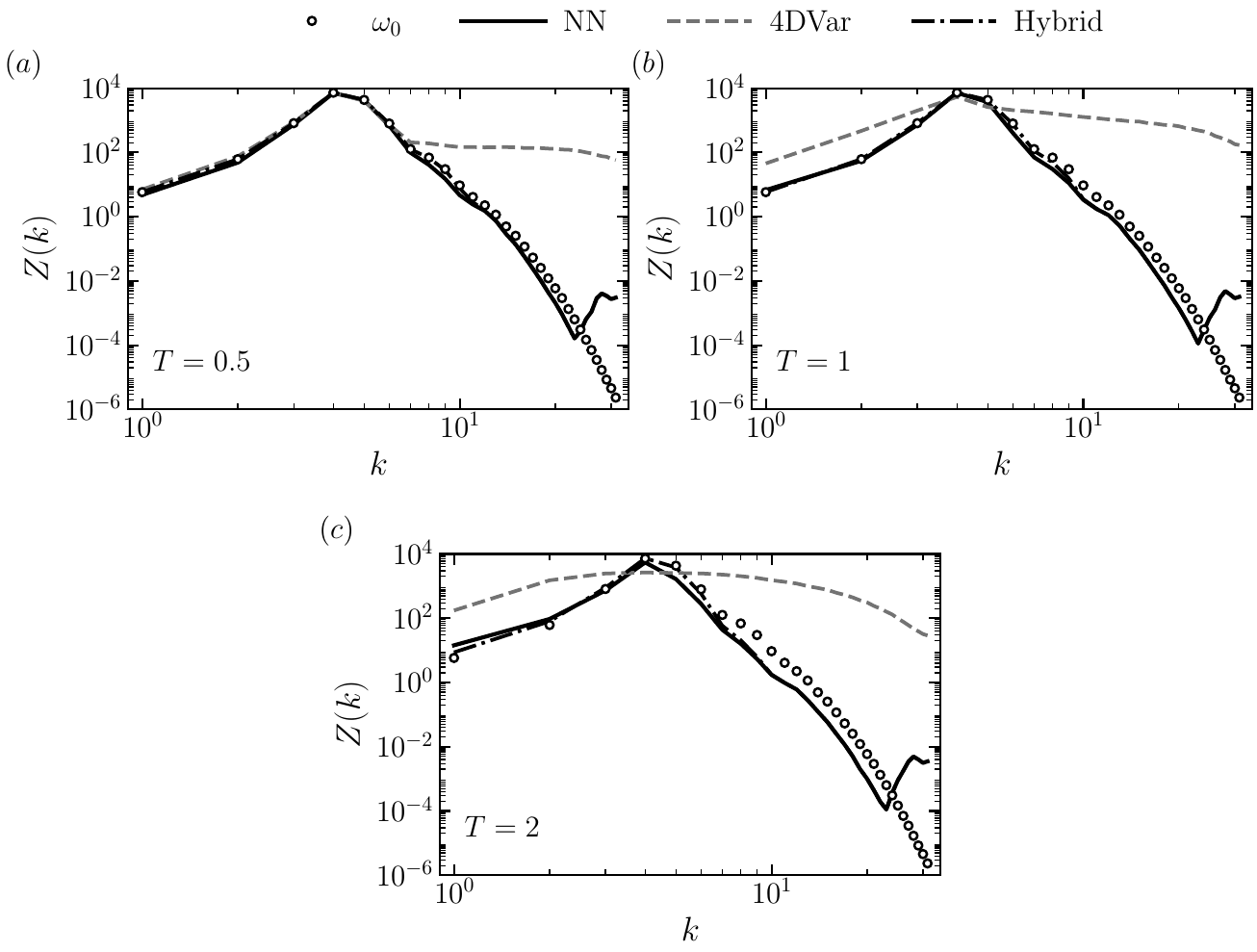}
\caption{Mean shell-averaged enstrophy spectra \(Z(k)\) of the true initial state (open circles), NN (black solid), 4DVar (gray dashed), and Hybrid (black dash-dotted), over 100 paired test states at (a) \(T=0.5\), (b) 1, and (c) 2. Here \(Z(k)\) is the mean squared magnitude of the orthonormal discrete Fourier transform of the vorticity over modes whose rounded wavenumber magnitude is \(k\).}
\label{fig:spectra}
\end{figure}

Which scales does the hybrid repair? The spectra of the three estimates answer this scale by scale (Fig.~\ref{fig:spectra}).
The data-driven and hybrid spectra both follow the true spectrum near its peak and fall below it at smaller scales, increasingly so as \(T\) grows, as expected of estimates that approach the conditional mean.
At intermediate wavenumbers, the hybrid restores part of the content that the network attenuates, whereas at \(k\gtrsim12\) it leaves the network spectrum essentially unchanged, consistent with the weight \(S_0^{1/2}\), which keeps corrections at these scales small.
The physics-based spectrum, in contrast, exceeds the true spectrum by orders of magnitude at small scales and, at \(T\ge1\), also at the largest scales.
\begin{figure}[H]
\centering
\includegraphics[width=0.72\linewidth]{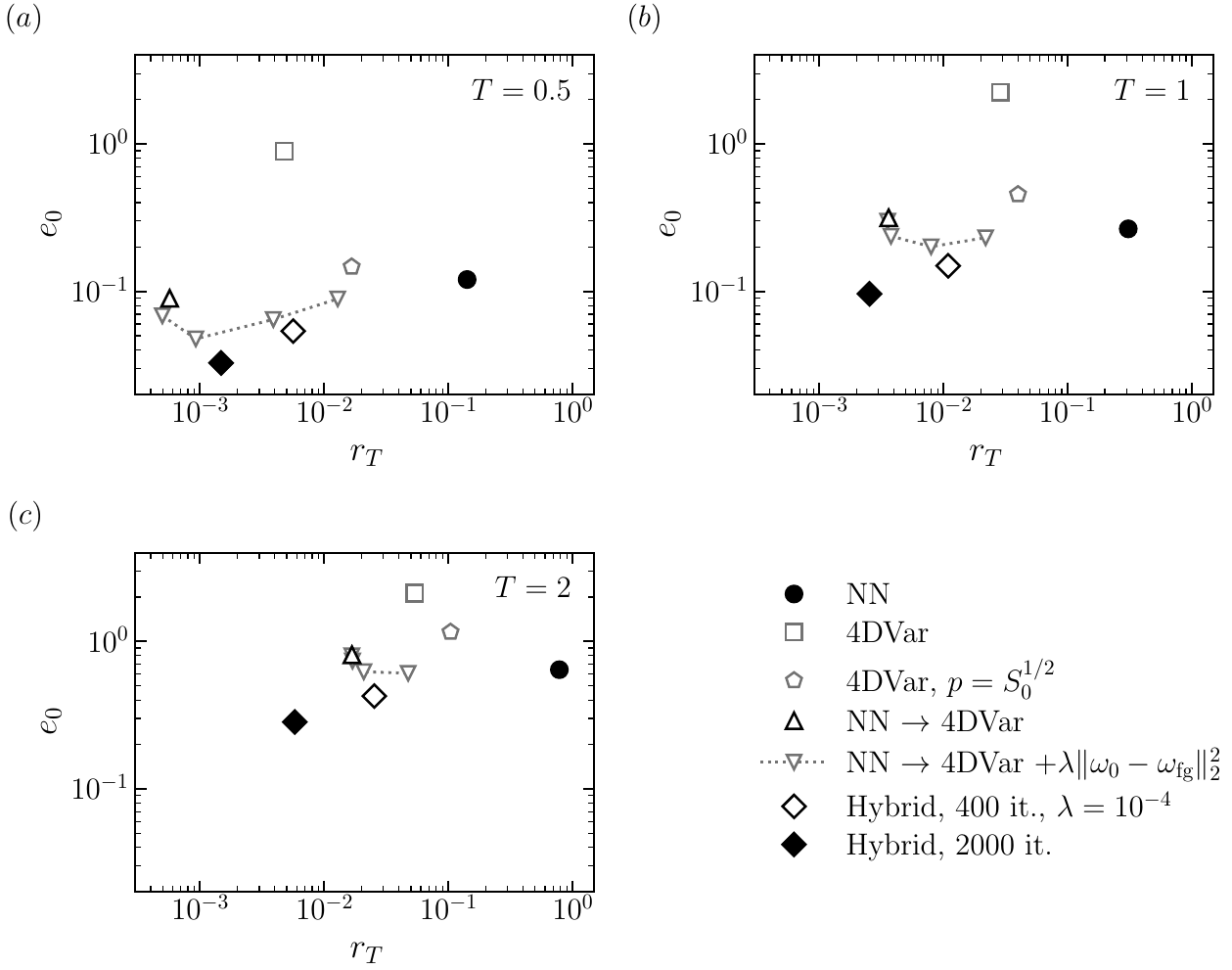}
\caption{Variants of 4DVar using training statistics: mean \(e_0\) against mean \(r_T\) for 100 paired test states at (a) \(T=0.5\), (b) 1, and (c) 2.
4DVar from the observation uses the velocity metric (squares) or the spectral weight \(p=S_0^{1/2}\) (pentagons); 4DVar from the network estimate with the velocity metric is shown without (upright triangles) and with an isotropic penalty toward the first guess, \(\lambda=10^{-4}\), \(10^{-3}\), \(10^{-2}\), and \(10^{-1}\) from left to right (connected downward triangles).
The open diamond is the hybrid after 400 iterations with a background term \(\lambda=10^{-4}\); with \(\lambda=10^{-3}\) and \(10^{-2}\), the results coincide with it and are not shown.
All optimizations use 400 iterations except the filled diamond, the hybrid after 2000 iterations without a background term.}
\label{fig:variants}
\end{figure}

Which of the two ingredients, the first guess or the preconditioning, is responsible?
Figure~\ref{fig:variants} separates them by placing variants of 4DVar that use the training statistics in different ways in the plane of terminal residual and initial-state error.
The spectral preconditioning alone, started from the observation, lowers the error of 4DVar several-fold at \(T=0.5\) but leaves it above 1 at \(T=2\).
Spectral preconditioning is far more effective when sparse observations are distributed over the whole assimilation window~\cite{Ke2026}; with a single terminal observation, the information about the early flow that such observations provide is absent, and the weight alone cannot supply it.
The network first guess alone, with the velocity metric, reaches small residuals but moves away from the network estimate at \(T\ge1\) as the iterations proceed.
Adding a penalty \(\lambda\|\omega_0-\omega_{\mathrm{fg}}\|_2^2\) toward the first guess does not help: at \(T\ge1\), no value of \(\lambda\) between \(10^{-4}\) and \(10^{-1}\) comes close to the hybrid.
Only the network first guess combined with the spectral preconditioning lowers both errors at every horizon: the first guess supplies the energetic scales, and the preconditioning prevents the optimization from replacing them, or the attenuated small scales, with atypical content.
An explicit background term is not needed in addition: a term \(\lambda\sum_{\bk}|\mathcal{F}[\omega_0-\omega_{\mathrm{fg}}]|^2/S_0\) with \(\lambda\) between \(10^{-4}\) and \(10^{-2}\) leaves the initial-state error essentially unchanged.

Having found the most accurate of the estimators considered, we ask how close it comes to what the observation permits: how much of \(\omega_0\) can be recovered from \(\omega_T\) at all?
As a reference, we computed the error of a linear-Gaussian (LG) estimator, shown by the triangles in Fig.~\ref{fig:hybrid}(a).
It linearizes the dynamics about the true initial state, adopts a Gaussian prior with the climatological covariance \(S_0\), and assumes an observation uncertainty \(\varepsilon\) relative to the root-mean-square vorticity.
Let \(\mathbf{M}_T\) be the tangent map of Sec.~\ref{sec:bayes}, computed for 16 test states at \(T\in\{0.5,1,2\}\), let \(\mathbf{B}\) be the prior covariance, diagonal in Fourier space with entries \(S_0\), and let \(\sigma=\varepsilon\,\omega_{T,\mathrm{rms}}\).
With the singular value decomposition \(\mathbf{M}_T\mathbf{B}^{1/2}=\tilde{\mathbf{U}}\,\mathrm{diag}(\tilde{s}_i)\,\tilde{\mathbf{V}}^{\top}\), the posterior covariance of the linearized problem is
\begin{equation}
    \mathbf{P}=\mathbf{B}^{1/2}\tilde{\mathbf{V}}\,\mathrm{diag}\!\left(\frac{\sigma^2}{\sigma^2+\tilde{s}_i^2}\right)\tilde{\mathbf{V}}^{\top}\mathbf{B}^{1/2},
    \label{eq:lg}
\end{equation}
and the reference error is \((\mathrm{tr}\,\mathbf{P})^{1/2}/\|\omega_0\|_2\).
Directions with \(\tilde{s}_i\gg\sigma\) are determined by the observation, whereas directions with \(\tilde{s}_i\ll\sigma\) retain their prior variance.
The reference is indicative rather than a strict bound for the nonlinear problem.

The reference error grows with \(T\) [Fig.~\ref{fig:hybrid}(a)], which reflects the information that viscous decay removes from the observation, and the hybrid error grows in the same way.
It lies a few times above the reference for \(\varepsilon=10^{-4}\) and is comparable to it for \(\varepsilon=10^{-2}\).
Taking \(\varepsilon\) equal to the residual that the hybrid actually reaches, which exceeds \(10^{-3}\), the hybrid comes within a factor of two to three of what the observation, at that resolution, determines about the past.

\subsection{Initial states outside the training distribution}
\label{sec:res_ood}

The accuracy of the hybrid is borrowed from the training data, which supply both its first guess and its preconditioning.
In applications, the flow to be reconstructed need not resemble the training data, and two questions then arise: how much does the reconstruction degrade, and can the degradation be recognized without access to the truth?

\begin{figure}[H]
\centering
\includegraphics[width=0.98\linewidth]{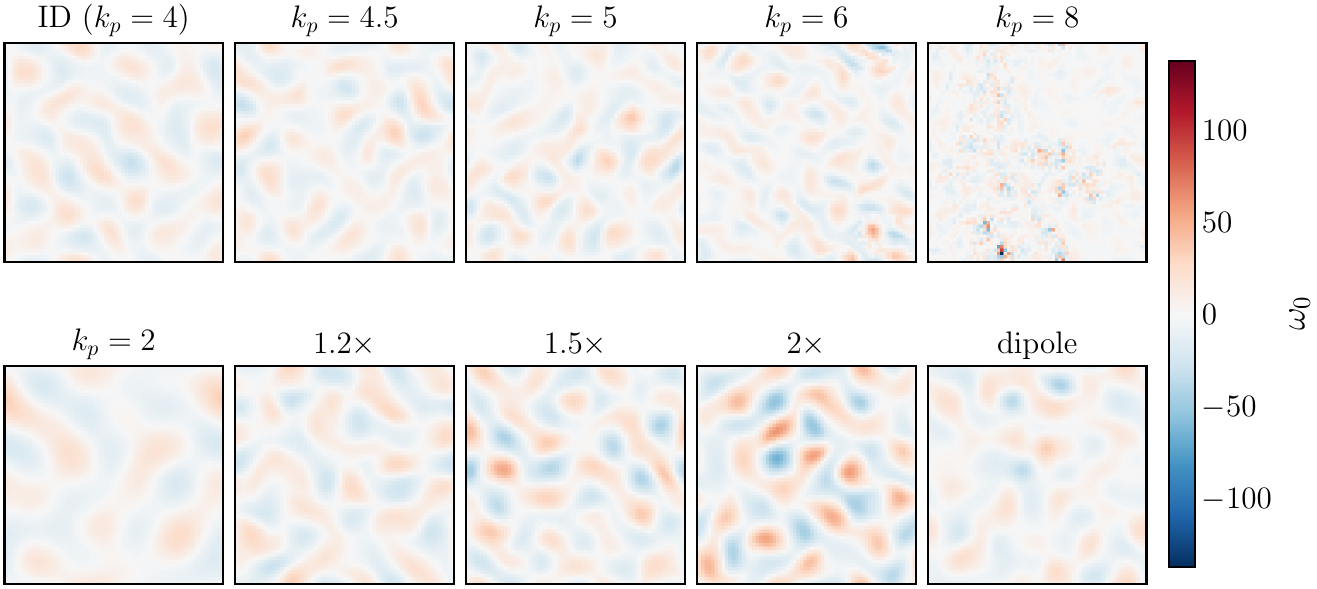}
\caption{Example true initial vorticity fields \(\omega_0\) for the in-distribution (ID) reference and the nine shifted families, one saved state per family on the periodic domain \([0,1]^2\).
Top row, from left to right: ID with \(k_p=4\), and spectral peaks \(k_p=4.5\), 5, 6, and 8.
Bottom row: \(k_p=2\), initial-vorticity root-mean-square amplitudes multiplied by 1.2, 1.5, and 2, and the vortex-pair family.
All panels share the same symmetric linear color scale, so differences in amplitude are retained.}
\label{fig:ood_examples}
\end{figure}

To answer them, we generated nine families of 32 initial states, which we refer to as shifted families, each with one ingredient of the dataset generator changed (Fig.~\ref{fig:ood_examples}).
The spectral peak moves from \(k_p=4\) to \(k_p=4.5\), 5, 6, 8, or 2; the root-mean-square vorticity of \(\omega_0\) is multiplied by 1.2, 1.5, or 2; or a pair of opposite-signed Gaussian vortices is superposed on a random \(k_p=4\) field, with the combined field normalized to a root-mean-square vorticity of 10.

To judge how much the network adds to linear regression on the same statistics, we include the Wiener filter, the best linear estimate of \(\omega_0\) from \(\omega_T\).
For a statistically homogeneous flow, it estimates each Fourier mode separately, \(\mathcal{F}[\hat{\omega}_0](\bk)=[C(\bk)/S_T(\bk)]\,\mathcal{F}[\omega_T](\bk)\), where \(C\) is the cross-spectrum of \(\omega_0\) and \(\omega_T\) and \(S_T\) the spectrum of \(\omega_T\), both computed from the 4900 non-test initial states and their observations.

\begin{figure}[H]
\centering
\includegraphics[width=0.78\linewidth]{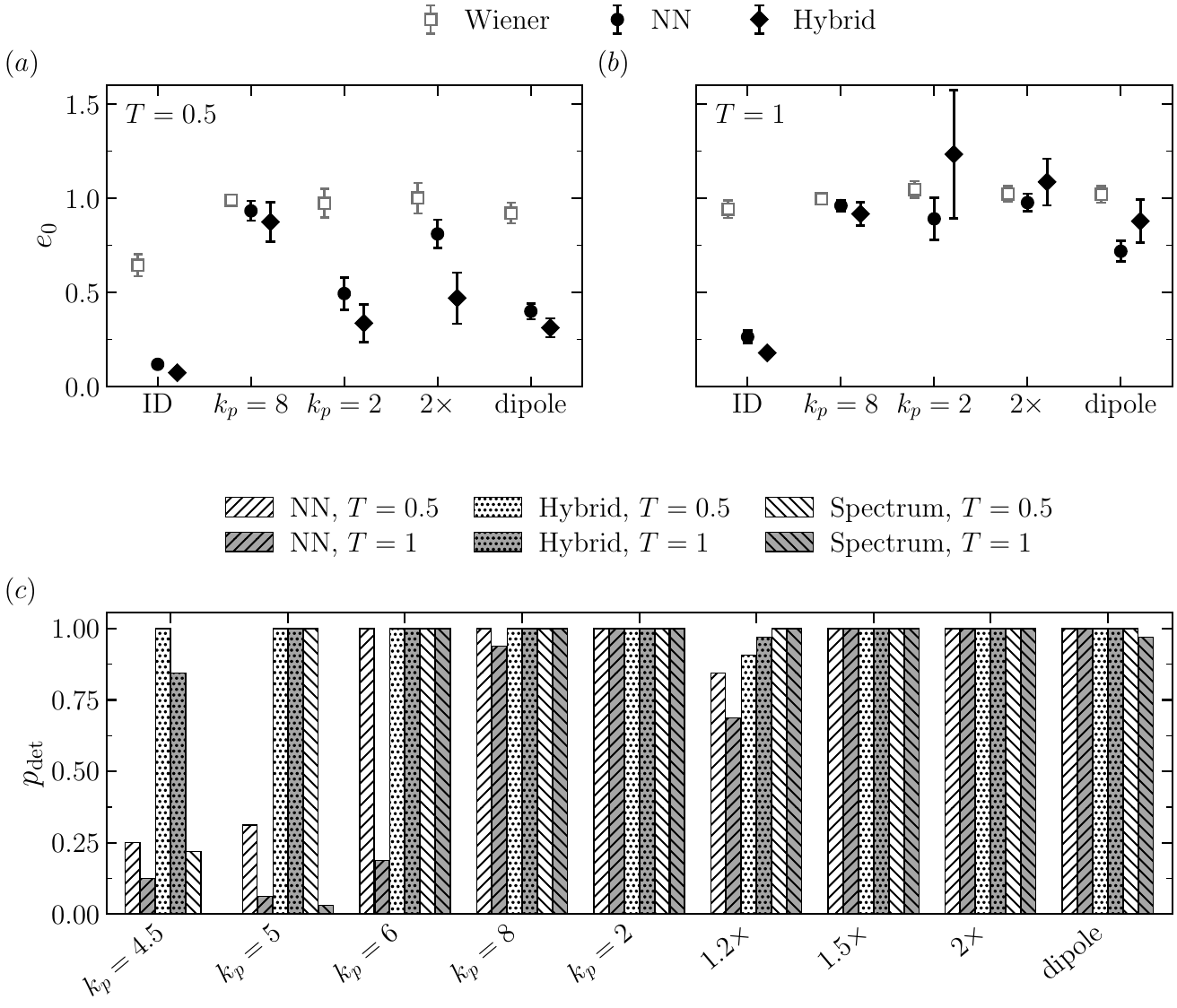}
\caption{Initial states outside the training distribution.
(a), (b) Initial-state error \(e_0\) at \(T=0.5\) and 1. Wiener (gray open squares), NN (black circles), and Hybrid (black diamonds) use the same 32 states in each family; symbols and error bars give means and one standard deviation.
(c) Fraction \(p_{\rm det}\) of states flagged as out of distribution by the NN residual, Hybrid residual, and an observation-only spectral detector, distinguished by hatching; white and gray fills indicate \(T=0.5\) and 1.
Each threshold is the 95th percentile over 32 in-distribution calibration states. The spectral score measures the distance of the shell spectrum of the observation from the spectra of the non-test observations at the same horizon, in units of their covariance. Amplitude factors refer to the initial-vorticity root-mean-square value.}
\label{fig:ood}
\end{figure}

The reconstruction degrades appreciably once the prior no longer applies [Figs.~\ref{fig:ood}(a) and \ref{fig:ood}(b), four representative families].
In distribution, the network error is a fraction of the Wiener-filter error, and the hybrid lowers it further; its errors here are about twice those of Sec.~\ref{sec:res_hybrid} because these runs share one line search among all states of a horizon, which slows convergence.
Outside the training distribution, the network loses much of its advantage over the linear filter, most clearly for \(k_p=8\).
At \(T=0.5\), the hybrid still improves on the network for every family, but at \(T=1\) it ends worse than the network for three of the four families, with errors comparable to that of the zero field.
For the shifted families, the optimization does not reach a state consistent with the observation within the iteration budget; both the loss of small-scale information and a preconditioning that does not match the shifted spectrum may contribute.

The second question, the recognition of such cases, has a more favorable answer: the degradation leaves a trace in the terminal residual.
We set a threshold at the 95th percentile of the residual of 32 in-distribution states optimized together with the shifted families, which corresponds to a false-positive rate of about 5\%, and counted the shifted states above it [Fig.~\ref{fig:ood}(c)].
After the hybrid optimization, the residual flags at least 84\% of the states in every shifted family at both horizons.
The residual of the network estimate alone, in contrast, misses most states of the mildest spectral shifts, \(k_p=4.5\) and 5, and at \(T=1\) also \(k_p=6\).

Some shifts, however, are visible in the observation itself, and the residual is useful only if it adds to them.
As a baseline that involves no reconstruction, we flag an observation whose shell-averaged spectrum lies far from the spectra of the non-test observations at the same horizon, measured in units of their covariance.
This spectral detector flags every amplitude shift and every shift of the spectral peak by 2 or more, but it misses most states of the mildest shifts, \(k_p=4.5\) at both horizons and \(k_p=5\) at \(T=1\), which the hybrid residual flags in most or all cases.
The residual is thus most informative precisely for the shifts that change the spectral shape too little to be seen in the observation.

The separation develops during the optimization.
At \(T=1\), the mean residual of the in-distribution states falls from 33\% to 1.9\%, whereas for the shifted families it ends between 2.4\% and 20\%.
For an in-distribution state, the first guess and the preconditioning place the optimization where the equations can be satisfied by small, typical corrections; for a shifted state they do not, and the optimization stalls at a larger residual.
The residual thus acts as the observation-space consistency check of data assimilation~\cite{Desroziers2005}, here applied to a learned prior.

\section{Discussion}
\label{sec:discussion}

The results examined so far answer the question raised in Sec.~\ref{sec:intro} about why a learned first guess helps 4DVar.
Two explanations were contrasted there: the first guess either avoids spurious local minima of a nonconvex cost, or selects among nearly degenerate minimizers of a cost that is flat along many directions.
The present results support the second.
Started from the observation, from the zero field, and from the network estimate, 4DVar reaches terminal residuals below 0.5\% in all three cases, but initial-state errors that differ by an order of magnitude (Sec.~\ref{sec:res_observability}); the optimization does not stall at a poor minimum, but approaches a different past that is equally consistent with the observation.
In this setting, the first guess therefore acts as a prior rather than as a remedy for nonconvexity, and the metric of the corrections decides how far the optimization departs from it along the weakly observable directions (Sec.~\ref{sec:res_hybrid}).

The results also indicate where in wavenumber space each source of information acts.
At the residual level that the hybrid reaches, the observation determines the energetic scales and still distinguishes typical alternatives at \(12\lesssim|\bk|\lesssim16\), whereas at smaller scales the choice is left to the prior (Sec.~\ref{sec:res_observability}).
The hybrid follows this division only in part.
It restores much of the content that the network attenuates at intermediate wavenumbers, but it leaves the network spectrum essentially unchanged at \(k\gtrsim12\) (Fig.~\ref{fig:spectra}), because the weight \(S_0^{1/2}\) keeps corrections at these scales small.
Part of the remaining gap to the linearized reference may therefore lie in the band that the observation still resolves but the preconditioning suppresses, which suggests that a weight adapted to the observability of each scale, and not only to its typical amplitude, could recover more of the initial state.

For this flow, the trade-off between recovering the past and reproducing the observation is thus a property of the two single-source estimators examined here, not of the inverse problem.
A network that approximates the posterior mean is not expected to reproduce the observation, and 4DVar without a prior maximizes a likelihood that is nearly flat along most small-scale directions.
Generative models that sample the posterior rather than return its mean~\cite{Chung2023DPS,Rozet2023,Shu2023} are designed to produce realizations with prior-consistent small-scale content, and whether such samples can also reproduce the observation without a dynamical correction is an open question that the present diagnostics are suited to answer.

For practice, the most useful outcome is a diagnostic that requires no truth.
For a learned reconstruction alone, the terminal residual measures how far the estimate is from a solution that reproduces the observation; after a dynamical correction, it indicates whether the learned prior applies, at the cost of the forward and adjoint integrations of 4DVar.
Whenever a reconstructed past is used to forecast, to compute fluxes, or to identify precursors of an event~\cite{Hoyas2025,Koshikawa2026}, we recommend that a learned reconstruction be reported with its terminal residual in addition to its initial-state error.

How far these conclusions extend beyond the present setting depends on the choices that made the analysis possible.
The results were obtained in twin experiments with full-field observations of a two-dimensional flow at a Reynolds number \(U\ell/\nu\) between 9 and 13, in which the model is exact.
These choices make the true initial state, the full tangent map, and the linear-Gaussian reference available, and they limit the generality of the quantitative results; in particular, the dominance of viscosity in the loss of small-scale information is to be expected in this regime.
Observation noise has a limited effect on the combined estimate: with Gaussian noise of 5\% of the root-mean-square vorticity added to \(\omega_T\), and a background term weighted by the noise level, its initial-state error after 400 iterations barely changes, whereas the error of 4DVar without a prior at \(T=0.5\) doubles.
Noise would, however, raise the residual floor of in-distribution states and thus weaken the detection of mild shifts.
Sparse observations, model error, and forcing enlarge the set of initial states consistent with the data and therefore increase the role of the prior.
In three-dimensional turbulence at high Reynolds numbers, small-scale uncertainty can reach the large scales in finite time~\cite{Thalabard2020}, the dynamical constraint then selects a distribution of past states rather than a single one, and the balance between the two sources is expected to shift further toward the prior.

\section{Conclusions}
\label{sec:conclusions}

Reconstructing the past of a turbulent flow requires information that the later observation does not contain.
We compared two sources of this information, a statistical prior learned by a neural network and the dynamical constraint enforced by adjoint-variational data assimilation, together with their combination, for decaying two-dimensional turbulence in a setting small enough for the full tangent map of the dynamics to be computed.

Each source of information falls short in a specific way.
In this low-Reynolds-number regime, the observation retains almost no information about the small scales of the initial state, consistent with a viscous loss in the linearized sense; without a prior, 4DVar fills the unresolved directions with structures that are atypical of the flow.
The network supplies typical large scales, but its estimate is not mapped onto the observation, and fine-tuning with a residual penalty moves it only along a short trade-off curve.
Combining the network first guess with spectral preconditioning lets the equations select a typical past from among those consistent with the observation, which lowers the initial-state error several-fold relative to the network and by an order of magnitude relative to 4DVar, at a lower residual than either beyond the shortest horizon.
Its error lies within a factor of two to three of a linearized reference evaluated at the uncertainty implied by its own residual.
When the prior does not describe the flow, the combination no longer improves on the network at long horizons, but the residual it leaves separates these cases from in-distribution ones.

In the present setting, these findings suggest a simple division of roles: statistical priors determine which past is typical, dynamical constraints determine which past is consistent with the observation, and the residual of the equations shows when the two disagree.

\begin{acknowledgments}
This work is supported by the National Science Foundation under Grant Nos.~2332057 and 2431610.
AI-based tools were used to assist with drafting and language editing of the manuscript; the authors take full responsibility for its content.
\end{acknowledgments}

\section*{Author declarations}
\subsection*{Conflict of interest}
The authors have no conflicts to disclose.

\subsection*{Author contributions}
\textbf{Yexiao He:} Investigation (lead); Software (lead); Formal analysis (lead); Visualization (lead); Writing -- original draft (lead).
\textbf{Hongyi Ke:} Software (supporting); Methodology (supporting).
\textbf{Junhao Zhao:} Software (supporting); Data curation (supporting).
\textbf{Bowei Tian:} Software (supporting); Data curation (supporting).
\textbf{Ang Li:} Supervision (supporting); Writing -- review \& editing (supporting).
\textbf{Qi Wang:} Conceptualization (lead); Supervision (lead); Methodology (lead); Funding acquisition (lead); Writing -- review \& editing (lead).

\section*{Data availability}
The data that support the findings of this study, and the code for the data-driven inverse model, the data assimilation, and the evaluation, are available from the corresponding author upon reasonable request and will be made openly available upon publication.

\bibliography{Manuscript}

\end{document}